\documentclass[twocolumn]{aastex701}

\usepackage[utf8]{inputenc}
\usepackage[T1]{fontenc}
\usepackage{amsmath}
\usepackage{booktabs}
\usepackage{multirow}
\usepackage{enumitem}
\usepackage{xspace}
\hypersetup{colorlinks=true,linkcolor=blue,citecolor=blue,urlcolor=blue}
\graphicspath{{figures/}}

\usepackage[varvw,scale=1.08]{newtx} 
\usepackage{bm}

\newcommand{\JWST}{\textit{JWST}\xspace}
\newcommand{\HST}{\textit{HST}\xspace}
\newcommand{\Euclid}{\textit{Euclid}\xspace}

\newcommand{\Lya}{Ly$\alpha$\xspace}

\newcommand{\oiiiuv}{O\,\textsc{iii}]\xspace}

\newcommand{\ciii}{C\,\textsc{iii}]\xspace}
\newcommand{\civ}{C\,\textsc{iv}\xspace}
\newcommand{\heii}{He\,\textsc{ii}\xspace}
\newcommand{\niv}{N\,\textsc{iv}]\xspace}
\newcommand{\MUV}{M_{\rm UV}}
\newcommand{\zspec}{13.47}     
\newcommand{\zspecup}{0.11}    
\newcommand{\zspeclo}{0.04}    
\newcommand{\zspecfull}{\zspec^{+\zspecup}_{-\zspeclo}}   
\newcommand{\muvval}{-20.62}  
\newcommand{\muvup}{0.19}
\newcommand{\muvlo}{0.15}
\newcommand{\muvfull}{\muvval^{+\muvup}_{-\muvlo}}   
\newcommand{\betaval}{-2.13}  
\newcommand{\betaplus}{0.42}
\newcommand{\betaminus}{0.35}
\newcommand{\betafull}{\betaval^{+\betaplus}_{-\betaminus}}   
      
\newcommand{\target}{ZENITH-z13\xspace}

\shorttitle{A luminous galaxy at $z \approx \zspec$}
\shortauthors{Akins et al.}

\begin{document}

\title{ZENITH: Spectroscopic confirmation of a UV-luminous galaxy at $\bm{z \approx \zspec}$ in the COSMOS field}

\author[0000-0003-3596-8794]{Hollis B. Akins}
\affiliation{Department of Astrophysical Sciences, Princeton University, 4 Ivy Lane, Princeton, NJ 08544, USA}
\altaffiliation{NASA Einstein Fellow}
\email{hollis.akins@gmail.com}

\author[0000-0002-0930-6466]{Caitlin M. Casey}
\affiliation{Department of Physics, University of California, Santa Barbara, CA 93106, USA}
\affiliation{Cosmic Dawn Center (DAWN), Denmark}
\email{cmcasey@ucsb.edu}

\author[0000-0002-3560-8599]{Maximilien Franco}
\affiliation{Institut d'Astrophysique de Paris, UMR 7095, CNRS, and Sorbonne Universit\'e, 98 bis boulevard Arago, 75014 Paris, France}
\email{francomaximilien.astro@gmail.com}

\author[0000-0001-8519-1130]{Steven L. Finkelstein}
\affiliation{Department of Astronomy, The University of Texas at Austin, 2515 Speedway Blvd Stop C1400, Austin, TX 78712, USA}
\affiliation{Cosmic Frontier Center, The University of Texas at Austin, Austin, TX 78712, USA}
\email{stevenf@astro.as.utexas.edu}

\author[0000-0002-9604-343X]{Michael Boylan-Kolchin}
\affiliation{Department of Astronomy, The University of Texas at Austin, 2515 Speedway Blvd Stop C1400, Austin, TX 78712, USA}
\affiliation{Cosmic Frontier Center, The University of Texas at Austin, Austin, TX 78712, USA}
\affiliation{Weinberg Institute for Theoretical Physics, The University of Texas at Austin, Austin, TX 78712, USA}
\email{mbk@astro.as.utexas.edu}

\author[0009-0008-1481-0238]{Naomi Carl}
\affiliation{Department of Physics, University of California, Santa Barbara, CA 93106, USA}
\email{nfcarl@ucsb.edu}

\author[0000-0003-1949-7638]{Christopher J. Conselice}
\affiliation{Jodrell Bank Centre for Astrophysics, Alan Turing Building, University of Manchester, Oxford Road, Manchester M13 9PL, UK}
\email{conselice@manchester.ac.uk}

\author[0000-0001-8460-1564]{Pratika Dayal}
\affiliation{Canadian Institute for Theoretical Astrophysics, 60 St George St, University of Toronto, Toronto, ON M5S 3H8, Canada}
\affiliation{David A. Dunlap Department of Astronomy and Astrophysics, University of Toronto, 50 St George St, Toronto, ON M5S 3H4, Canada}
\affiliation{Department of Physics, 60 St George St, University of Toronto, Toronto, ON M5S 3H8, Canada}
\email{pratika.dayal@utoronto.ca}

\author[0000-0002-9382-9832]{Andreas L. Faisst}
\affiliation{Caltech/IPAC, 1200 E. California Blvd., Pasadena, CA 91125, USA}
\email{afaisst@ipac.caltech.edu}

\author[0000-0001-7201-5066]{Seiji Fujimoto}
\affiliation{David A. Dunlap Department of Astronomy and Astrophysics, University of Toronto, 50 St. George Street, Toronto, Ontario, M5S 3H4, Canada}
\affiliation{Dunlap Institute for Astronomy and Astrophysics, University of Toronto, 50 St. George Street, Toronto, Ontario, M5S 3H4, Canada}
\email{seiji.fujimoto@utoronto.ca}

\author[0000-0002-3301-3321]{Michaela Hirschmann}
\affiliation{Institute of Physics, Laboratory for Galaxy Evolution and Spectral Modelling, \'Ecole Polytechnique F\'ed\'erale de Lausanne, Observatoire de Sauverny, Chemin Pegasi 51, 1290 Versoix, Switzerland}
\affiliation{INAF, Osservatorio Astronomico di Trieste, Via Tiepolo 11, 34131 Trieste, Italy}
\email{michaela.hirschmann@epfl.ch}

\author[0000-0001-9840-4959]{Kohei Inayoshi}
\affiliation{Kavli Institute for Astronomy and Astrophysics, Peking University, Beijing 100871, China}
\email{inayoshi@pku.edu.cn}

\author[0000-0002-6610-2048]{Anton M. Koekemoer}
\affiliation{Space Telescope Science Institute, 3700 San Martin Drive, Baltimore, MD 21218, USA}
\email{koekemoer@stsci.edu}

\author[0000-0002-4965-6524]{Ting-Yi Lu}
\affiliation{Department of Physics, University of California, Santa Barbara, CA 93106, USA}
\email{tylu@ucsb.edu}

\author[0000-0001-7711-3677]{Claudia Maraston}
\affiliation{Institute of Cosmology and Gravitation, University of Portsmouth, Burnaby Road, Portsmouth PO1 3FX, UK}
\email{claudia.maraston@port.ac.uk}

\author[0000-0001-9189-7818]{Crystal L. Martin}
\affiliation{Department of Physics, University of California, Santa Barbara, CA 93106, USA}
\email{cmartin@ucsb.edu}

\author[0000-0001-5846-4404]{Bahram Mobasher}
\affiliation{Department of Physics and Astronomy, University of California, Riverside, 900 University Avenue, Riverside, CA 92521, USA}
\email{bahram.mobasher@ucr.edu}

\author[0000-0002-8984-0465]{Julian B. Mu\~noz}
\affiliation{Department of Astronomy, The University of Texas at Austin, 2515 Speedway Blvd Stop C1400, Austin, TX 78712, USA}
\affiliation{Cosmic Frontier Center, The University of Texas at Austin, Austin, TX 78712, USA}
\email{julianbmunoz@utexas.edu}

\author[0000-0003-0427-8387]{R. Michael Rich}
\affiliation{Department of Physics and Astronomy, University of California, Los Angeles, 430 Portola Plaza, Los Angeles, CA 90095-1547, USA}
\email{rmr@astro.ucla.edu}

\author[0000-0002-4271-0364]{Brant E. Robertson}
\affiliation{Department of Astronomy and Astrophysics, University of California, Santa Cruz, 1156 High Street, Santa Cruz, CA 95064, USA}
\email{brant@ucsc.edu}

\author[0000-0002-9136-8876]{Claudia Scarlata}
\affiliation{Minnesota Institute for Astrophysics, University of Minnesota, 116 Church Street SE, Minneapolis, MN 55455, USA}
\email{mscarlat@umn.edu}

\author[0000-0002-0517-7943]{Stephen Serjeant}
\affiliation{School of Physical Sciences, The Open University, Milton Keynes MK7 6AA, UK}
\email{stephen.serjeant@open.ac.uk}

\author[0000-0001-8169-7249]{Stephanie M. Urbano Stawinski}
\affiliation{Department of Physics, University of California, Santa Barbara, CA 93106, USA}
\email{ststawinski@gmail.com}

\author[0000-0003-4793-7880]{Fabian Walter}
\affiliation{Max Planck Institute for Astronomy, K\"onigstuhl 17, 69117 Heidelberg, Germany}
\email{walter@mpia.de}

\author[0000-0002-7051-1100]{Jorge A. Zavala}
\affiliation{Department of Astronomy, University of Massachusetts Amherst, 710 N Pleasant Street, Amherst, MA 01003, USA}
\email{jzavala@umass.edu}

\begin{abstract}
We present \textit{JWST}/NIRSpec~PRISM spectroscopy of \target, a luminous galaxy in the COSMOS-Web field observed as part of the ZENITH survey. 
While \target\ was selected as only a tentative $z\approx 14$ candidate, a sharp continuum break at 1.75\,$\mu$m confirms the redshift at $z_{\rm spec}=\zspecfull$. 
With no strong emission lines detected, the spectrum rules out a dusty emission line contaminant, and spectrophotometric modeling strongly disfavors a Balmer-break interpretation. 
\target\ has a UV absolute magnitude of $M_{\rm UV}=-20.62^{+0.19}_{-0.15}$, placing it among the most luminous sources at $z>13$, and is quite blue, with $\beta=-2.13^{+0.42}_{-0.35}$. 
The source is spatially resolved in the rest-UV, with a circularized effective radius of $\approx 360\,$pc, similar to other luminous, $z>10$ systems with weak emission lines.
However, deeper spectroscopy is needed to characterize the gas conditions and provide better constraints on the UV emission line properties, which are currently inconclusive. 
The confirmation of \target\ nonetheless demonstrates the importance of targeting a complete sample of high-redshift candidates, including more tentative (e.g., spatially extended and/or redder) objects, to establish the abundance and diversity of luminous galaxies at these epochs.
\end{abstract}


\section{Introduction}
\label{sec:intro}

The most UV-luminous galaxies at $z>12$ test how rapidly baryons were converted into stars within the first dark matter halos.
The short time available for growth and the rarity of massive halos at this epoch make this population particularly sensitive to the physics connecting halo assembly to UV luminosity \citep{mason2023brightest}.
The \textit{James Webb Space Telescope} (\JWST) has nevertheless revealed more luminous galaxies at $z\gtrsim10$ than many pre-launch models predicted \citep{finkelstein2023ceers,harikane2023comprehensive,casey2024cosmos,donnan2024jwst, robertson2024earliest,fontana2026too}.
In particular, the confirmation of remarkably luminous objects at $z\gtrsim 13$ \citep{carniani2024spectroscopic,naidu2026cosmic,donnan2026spectroscopic} poses a unique challenge, as these galaxies must have formed their stars within the first $\sim$300\,Myr of cosmic history.
The outstanding question is whether these galaxies have really assembled unusually massive stellar populations, or simply emit more UV light for a given stellar or halo mass than models assume.
Proposed explanations include highly efficient star formation \citep{dekel2023efficient,boylankolchin2025accelerated,somerville2025density}, short-lived bursts that scatter more numerous, lower-mass systems to high luminosities \citep{sun2023bursty,shen2023impact}, and enhanced UV output per unit stellar mass, perhaps due to a top-heavy IMF \citep[e.g.][]{yung2024are,mauerhofer2025synergising}.
Reduced dust attenuation \citep{ferrara2025blue} and the presence of active galactic nuclei (AGN), as inferred in GN-z11 \citep{maiolino2024small}, may also contribute to the high luminosities.
The UV luminosity function alone cannot distinguish an increase in the mean luminosity at fixed halo mass from greater scatter about that relation \citep{mason2023brightest,munoz2023breaking,gelli2024impact}, motivating constraints on the physical properties of individual galaxies.

Such constraints require spectroscopic confirmation, which fixes the redshift on which measurements of the luminosity, stellar mass, and star-formation history depend, and identifies the targets for which deep follow-up spectroscopy is worthwhile.
Broad-band photometry can confuse a Lyman break for a Balmer break or the combined effects of dust and strong nebular emission at lower redshift \citep{zavala2023dusty,arrabalharo2023confirmation}.
Even genuine high-redshift galaxies can have systematically overestimated photometric redshifts, with absorption near \Lya\ and photometric scatter contributing to the offsets \citep{hainline2024cosmos,donnan2026spectroscopic}.
At $z\gtrsim12$, however, H$\beta$ and [O\,\textsc{iii}]\,$\lambda5007$ lie beyond NIRSpec's wavelength coverage and UV lines may be weak, so confirmation often relies on sensitive measurements of the continuum break \citep{curtislake2023spectroscopic,carniani2024spectroscopic}.

The spectroscopically confirmed population at $z>10$ already spans a range of morphologies and rest-frame UV spectra at comparable luminosities.
GN-z11, GHZ2, and MoM-z14 are compact and exhibit prominent UV emission lines, including \niv\ and \civ\ \citep{bunker2023jades,castellano2024jwst,naidu2026cosmic}.
These spectra have revealed dense ionized gas and unusual abundance patterns (e.g., strongly elevated N/O), suggesting the presence of AGN or rapid enrichment in compact star-forming regions \citep{maiolino2024small,cameron2023nitrogen,castellano2024jwst}.
By contrast, GS-z14-0 and PAN-z14-1 are more extended and have weak or undetected UV lines \citep{carniani2024spectroscopic,donnan2026spectroscopic}.
The apparent association between compact morphology and strong nitrogen emission suggests that similar UV luminosities can arise under different star-formation conditions or different ionizing sources \citep{harikane2025jwst,donnan2026spectroscopic}.
However, the small sample and heterogeneous spectroscopic depths leave the extent of this diversity uncertain, motivating further identification and characterization of luminous galaxies at these early epochs.

Finding these rare, luminous sources requires wide-area imaging surveys combined with spectroscopic follow-up. 
In this Letter, we present the spectroscopic confirmation of \target, a luminous galaxy at $z=\zspecfull$. 
\target\ was selected from the COSMOS-Web survey, which covers $0.54$\,deg$^2$ with \JWST/NIRCam \citep{casey2023cosmos}, providing a large search volume for bright galaxies in the early Universe \citep{casey2024cosmos}, and followed up in the ZENITH NIRSpec program (GO\#7417; C.~M.~Casey et al.~\textit{in prep.}). 
We describe the imaging and spectroscopy in Section~\ref{sec:data}, present the redshift and rest-frame UV measurements in Section~\ref{sec:results}, and discuss their implications in Section~\ref{sec:discussion}.
Throughout this work, we assume a cosmology consistent with the Planck 2018 results \citep{planck2020cosmology}. 
All magnitudes are reported in the AB system \citep{oke1974absolute}.

\section{Data}
\label{sec:data}

\begin{figure*}[t!]
\centering
\includegraphics[width=\textwidth]{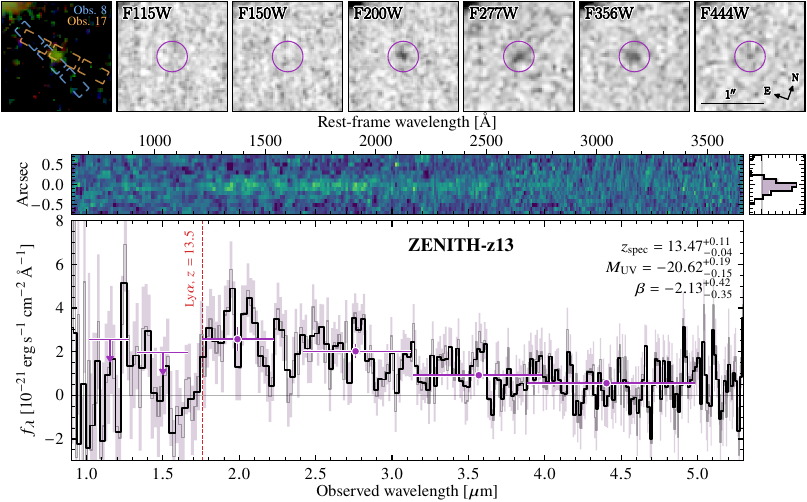}
\caption{\textit{Top:} RGB composite (blue: F115W+F150W; green: F200W+F277W; red: F356W+F444W) and $1.8''\times1.8''$ NIRCam cutouts of \target.
The MSA slitlets of the two visits are marked in blue (observation~8) and orange (observation~17).
\textit{Middle:} The combined two-dimensional spectrum, in SNR units, with the collapsed spatial profile at right.
\textit{Bottom:} The combined, photometrically calibrated NIRSpec/PRISM spectrum at native sampling (light) and binned by two pixels (solid).
Purple points show the NIRCam photometry; bands without a detection are shown as $1\sigma$ upper limits.
The dashed red line marks \Lya\ at $z=\zspec$.}
\label{fig:overview}
\end{figure*}

\subsection{Imaging and selection}
\label{sec:data:imaging}

\target\ lies in the COSMOS field, which has been observed with NIRCam imaging in F115W, F150W, F277W, and F444W as part of COSMOS-Web (GO\#1727; \citealt{casey2023cosmos}) and in F115W, F200W, and F356W as part of COSMOS-3D (GO\#5893, PI Kakiichi; see \citealt{meyer2025jwst}).
We combine the \JWST/NIRCam imaging with \HST/ACS F814W imaging from the original COSMOS survey \citep{koekemoer2007cosmos} and \Euclid/VIS Q1 data \citep{euclid2025cosmicdawn}.
We measure elliptical aperture photometry following a similar method to that of \citet{shuntov2025cosmos}; all fluxes are corrected to total using a Kron aperture correction for over 1.2M sources in the field (see H.~B.~Akins et al.~\textit{in prep.}).

\target\ was selected as a target for the ZENITH survey (GO\#7417; PIs Casey, Akins, Franco; see C.~M.~Casey et al.~\textit{in prep.}) as a $z>10$ candidate, with a photometric redshift $z_{\rm phot} \approx 14.2^{+0.8}_{-3.2}$.
The \HST\ and \JWST\ photometry is provided in Table~\ref{tab:properties}. 
\target\ is undetected ($<1.5\sigma$) in VIS, F814W, F115W, and F150W (and in a stack of the four bands), and detected at $3$--$6\sigma$ in F200W through F444W. 
NIRCam cutouts are shown in the top panels of Figure~\ref{fig:overview}.
With $P(z>7) \approx 0.85$ and a difference of only $\Delta\chi^2 = 1.2$ between the best high- and low-redshift solutions, \target\ was considered a \textit{tentative} $z>12$ candidate, and therefore not given the highest priority in the target selection process.
Nonetheless, its location in a part of the field with multiple more robust $z>10$ candidates nearby made it possible to target in the MOS observations facilitated by the NIRSpec MSA.

\begin{figure*}[ht!]
\centering
\includegraphics[width=\textwidth]{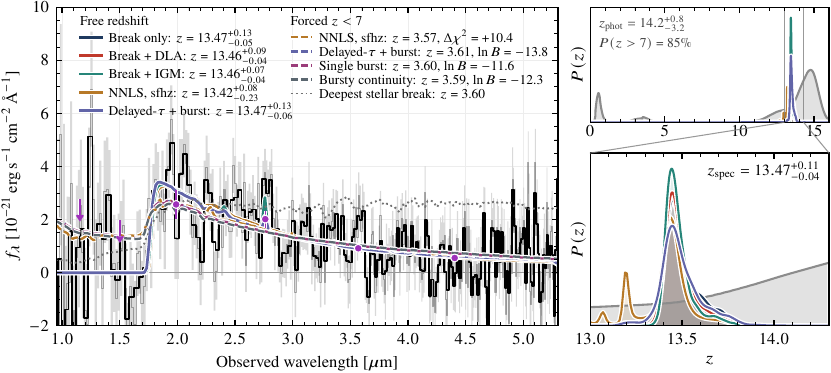}
\caption{\textit{Left:} The combined spectrum of \target, at native sampling (gray, with $1\sigma$ uncertainties) and binned by two pixels (black).
Solid lines show the median models of the four \textsc{bagpipes} fits and the best-fit EAZY template combination (Section~\ref{sec:results:redshift}); dashed lines show the corresponding \textsc{bagpipes} and template fits restricted to $z<7$. 
The gray dotted line shows an example model with the strongest possible stellar Balmer break. 
\textit{Right:} Redshift posteriors for the photometric fit (gray) and the five spectral fits over the full redshift range (top) and zoomed in (bottom). 
The spectroscopic fits consistently yield $z\approx13.47$. 
All low-$z$ models yield significantly worse fits, with $\ln B \lesssim -10$ ($\Delta\chi^2\approx 10$ for the template fit), strongly supporting the high-redshift interpretation.
While none of these models reach the strongest possible Balmer break strengths, this is largely due to the blue continuum slope from $2$--$5$\,$\mu$m, which disfavors an old stellar population.
}
\label{fig:zfit}
\end{figure*}

\subsection{NIRSpec spectroscopy}
\label{sec:data:spec}

The NIRSpec observations of \target\ (as MSA ID \#1059107) were obtained as part of the ZENITH program (GO\#7417) in two observations, in January and April 2026.
Observation 17 was taken on 2026 January 6 at a V3 position angle of 304$^\circ$, and observation 8 on 2026 April 24 at 105$^\circ$.
Both observations used the PRISM/CLEAR disperser with three-shutter slitlets and a three-point nod, for 3808\,s each.

We reduced the data with the \JWST calibration pipeline (v1.20.2; \citealt{bushouse2023jwst}) and CRDS context \texttt{jwst\_1481.pmap}, with several custom steps and adjustments to the default processing to improve the data quality (see H.~B.~Akins et al.~\textit{in prep.}).
First, we subtract a background model from the count-rate images, including both $1/f$ noise and the thermal ``picture-frame'' effect, which imprints distinct patterns at the detector edges after readout pattern changes. 
For this we use the CRDS \verb|pictureframe| reference files provided by STScI, and mask all slit traces to robustly measure the background.
For the final spectral extraction we adopt a \citet{horne1986optimal} optimal extraction profile.
We note that in observation 8, a neighboring source to the NE falls in the slitlet at one nod position (visible in the upper left corner of imaging cutouts shown in Figure~\ref{fig:overview}), so the default nodded background strategy results in a slight oversubtraction; for that exposure we adopt only the clean nod for the background estimation.

We combine the two visits into a single calibrated, stacked spectrum. 
Given the different centering and PA of the two visits, each is subject to different slit losses. 
We therefore calibrate each visit independently to the F200W--F444W photometry with a first-order polynomial before inverse-variance stacking the two 1D spectra. 
This approach inherently assumes that the spectrum is not strongly spatially-dependent, which appears to be a reasonable assumption based on the NIRCam morphology. 
Figure~\ref{fig:overview} shows the imaging and spectrum; we note that the stacked 2D spectrum is shown only for reference, and the stacked 1D spectrum is derived by stacking the individual 1D extractions. 
The 2D and 1D spectra from the individual visits are shown in Appendix~\ref{app:visits}. 

\section{Results}
\label{sec:results}

\begin{figure*}[ht!]
\centering
\includegraphics[width=0.8\linewidth]{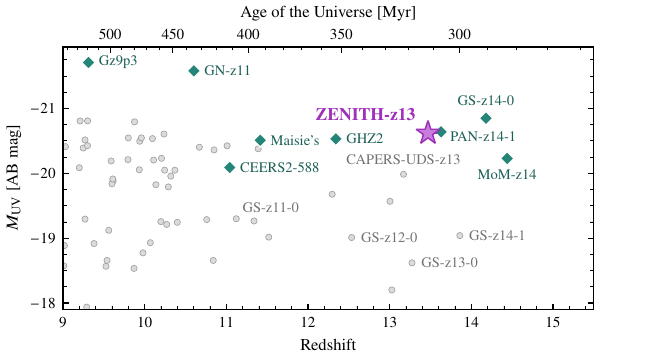}
\caption{UV absolute magnitude versus redshift for spectroscopically confirmed galaxies at $z>9$.
\target\ is shown in purple; teal diamonds show other notable, luminous galaxies at $\MUV \lesssim -20$ \citep{finkelstein2022long,arrabalharo2023confirmation,tacchella2023jades,boyett2024massive,castellano2024jwst,carniani2024spectroscopic,donnan2026spectroscopic,naidu2026cosmic,witstok2026on,harikane2026uv}. 
Note that PAN-z14-1 is drawn at $z+0.10$ for legibility, as it occupies nearly the same $z,M_{\rm UV}$ parameter space as \target. 
Gray circles show the full public NIRSpec archive, including fainter high-$z$ confirmations \citep{curtislake2023spectroscopic,robertson2023identification,carniani2024spectroscopic,donnan2026jwst}.}
\label{fig:muv_z}
\end{figure*}

\subsection{Spectroscopic redshift}
\label{sec:results:redshift}

The NIRSpec/PRISM spectrum of \target\ is shown in Figure~\ref{fig:overview}.
The spectrum exhibits a sharp break at $\approx1.75\,\mu$m and a blue continuum redward of it out to $5\,\mu$m. 
We identify this as the Lyman-$\alpha$ break at $z\approx 13.5$.
The continuum level of the stacked spectrum over 1.8--2.6\,$\mu$m is $40.3\pm2.8$\,nJy, compared to $-3.6\pm4.5$\,nJy immediately blueward of the break (1.5--1.7\,$\mu$m); the break is detected at $8.3\sigma$.
While there are a few pixels at $>2\sigma$ blueward of the break in each visit, these do not repeat between the two visits, and we therefore attribute them to noise (see Appendix~\ref{app:visits}).
Additionally, the break is present in both visits separately, albeit at lower signal-to-noise ratio (SNR).

We measure the redshift by fitting the stacked spectrum with \textsc{bagpipes} \citep{carnall2018inferring}, sampled with \textsc{nautilus} \citep{lange2023nautilus}.
The model is a young stellar population (age $<100$\,Myr) with a constant star-formation history from BPASS \citep{eldridge2017binary,stanway2018re} at fixed metallicity $Z = 0.1\,Z_\odot$, with nebular emission from \textsc{Cloudy} \citep{ferland2017release}, \citet{calzetti2000dust} dust attenuation, and \citet{inoue2014updated} IGM attenuation, convolved to the PRISM resolution. 
We also fit two additional variants of this model, adding a damped \Lya\ absorber with free column density \citep{teppergarcia2006voigt} or a damping wing from a partially neutral IGM \citep{miraldaescude1998reionization}, to test the sensitivity of the redshift solution to the precise break shape.
Finally, we ran a more flexible \textsc{bagpipes} fit, adopting a delayed-$\tau$ star-formation history and a recent burst, with free metallicity and ionization parameter.
All four fits give the same redshift (Figure~\ref{fig:zfit}), and we adopt $z = \zspecfull$ as the fiducial result by combining the four posterior distributions.
We obtain a similar result ($z = 13.42^{+0.08}_{-0.23}$) using a non-negative least-squares (NNLS) template fit to the spectrum and photometry with the EAZY \texttt{sfhz} templates \citep{brammer2008eazy}.

It is instructive to consider the possible low-redshift interloper solutions. 
Given the lack of emission lines in the spectrum, ruling out a dusty interloper \citep[e.g.,][]{naidu2022schrodingers,zavala2023dusty,arrabalharo2023confirmation}, the most plausible low-redshift alternative would be a Balmer break at $z\approx3.6$.\footnote{The photometric redshift posterior also has a secondary peak at $z\approx0.6$ (Figure~\ref{fig:zfit}), in which the blue $2$--$5\,\mu$m slope is the declining stellar continuum redward of the $1.6\,\mu$m bump. Such an SED cannot produce a sharp break at $1.75\,\mu$m, and with the spectrum included the template fit is worse than the high-redshift solution by $\Delta\chi^2\approx32$.}
To test this scenario against the data, we ran dedicated \textsc{bagpipes} spectrophotometric fits restricted to $z<7$.
To allow flexibility in the SED shape and break amplitude, we test three star-formation histories: a delayed-$\tau$ model with a recent burst, a single instantaneous burst, and a non-parametric SFH with the ``bursty continuity'' prior \citep{leja2019how,tacchella2022on}.
In all three, the star-formation history priors are constructed to allow ages up to the age of the Universe at each trial redshift, with metallicities up to $2\,Z_\odot$ and dust attenuation up to $A_V=6$, so the fits cover the maximally old, quiescent populations that produce the strongest possible Balmer breaks. 
All three models, when forced to $z<7$, return a Balmer break solution at $z\approx3.6$.
A similarly restricted NNLS template fit yields $z=3.57$.

The low-$z$ fits converge on a low-mass ($\log M_\star/M_\odot \approx 8.7$), low-metallicity ($Z \lesssim 0.02\,Z_\odot$), nearly dust-free ($A_V\approx0.1$) quiescent galaxy with an age of $\approx 0.7$--$1$\,Gyr.
Such a stellar population has a strong Balmer break, but, as Figure~\ref{fig:zfit} shows, not one strong enough to reproduce the observed break.
Stronger breaks are possible, either from more metal-rich or dustier stellar populations or from the dense-gas absorption seen in some little red dots \citep{inayoshi2025extremely,degraaff2025remarkable,naidu2025black}, but these would produce a red optical continuum, whereas the $2$--$5$\,$\mu$m continuum of \target\ is relatively blue.
The dotted line in Figure~\ref{fig:zfit} shows an example (a 0.5\,Gyr-old burst at solar metallicity with $A_V=1$) matched to the spectrum just redward of the break; while it comes closer to matching the break amplitude, it overpredicts the flux at 3.5--5.2\,$\mu$m by a factor of $\approx4$.
All low-$z$ models fail to simultaneously reproduce the depth of the break and the blue slope of the continuum. 
The high-redshift solution is therefore strongly preferred, with a Bayes factor $\ln B$ between $-11.6$ and $-13.8$ (for \textsc{bagpipes}) and $\Delta\chi^2 = +10.4$ (for the template fit).
Template fits with the \citet{larson2023spectral} and JADES \citep{hainline2024cosmos} sets reach the same conclusion.
These Bayes factors correspond to a probability of $10^{-6}$--$10^{-5}$ that \target\ lies at $z<7$.
We therefore consider the spectroscopic redshift of $z_{\rm spec} = \zspecfull$ robust.

We note that the spectroscopic redshift is on the low end of the (quite broad) photometric redshift posterior, $z\approx 14.2^{+0.8}_{-3.2}$ (Figure~\ref{fig:zfit}).
An IGM damping wing or a local DLA is often invoked to explain such offsets, by smoothing out the Lyman break \citep{hainline2024cosmos,asada2025improving,donnan2026spectroscopic}.
However, neither damping wing is required to fit the spectrum of \target; we discuss alternative explanations for the photo-$z$ offset in Section~\ref{sec:discussion}.

\subsection{Rest-UV physical properties}
\label{sec:results:uv}

From the Lyman-break fitting (Section~\ref{sec:results:redshift}), we estimate a UV magnitude $\MUV = \muvfull$ and UV slope $\beta = \betafull$, measured in the \citet{calzetti1994dust} windows.
Both measurements are set primarily by the photometry, to which the spectrum is calibrated, which is reflected in the uncertainties. 
Figure~\ref{fig:muv_z} places \target\ among spectroscopically confirmed galaxies at $z>10$.
At $\MUV \approx \muvval$ it is among the most UV-luminous galaxies known at $z>13$, comparable to GS-z14-0 \citep{carniani2024spectroscopic}, PAN-z14-1 \citep{donnan2026spectroscopic}, and MoM-z14 \citep{naidu2026cosmic}; 
at $z=\zspec$ it is the fifth most distant galaxy yet confirmed.

\begin{figure}[t!]
\centering
\includegraphics[width=\linewidth]{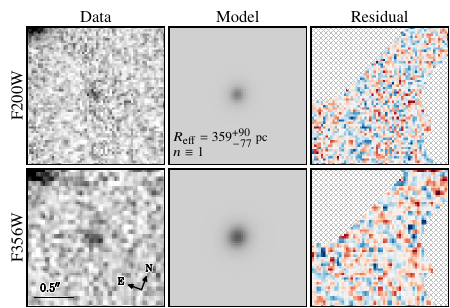}
\caption{The 2D S\'ersic profile modeling for \target. The panels show the data, best-fit model, and residual in F200W (top) and F356W (bottom), derived from the joint fit to all bands. Nearby sources are generously masked to avoid contamination. The resulting posteriors favor an extended source, with a circularized effective radius $\approx 360$ pc.}
\label{fig:sersic}
\end{figure}

We measure the size of \target\ with a joint fit to the six NIRCam bands of a single S\'ersic profile with index $n=1$, sharing its center, effective radius, axis ratio, and position angle across bands, convolved with empirical PSFs (Figure~\ref{fig:sersic}).
The fit gives a circularized effective radius $R_{\rm eff} = 0.105^{+0.026}_{-0.022}$\,arcsec, or $359^{+90}_{-77}$\,pc at $z=\zspec$ (semi-major-axis radius times $\sqrt{q}$, with axis ratio $q = 0.79^{+0.14}_{-0.19}$).
A point source model results in a significantly worse fit ($\Delta\chi^2 = 26$ for three fewer parameters), so we consider \target\ to be spatially resolved.
We note, however, that the imaging cannot distinguish a smooth extended profile from several compact star-forming clumps separated by $\lesssim0.1''$ ($\approx300$\,pc), as seen in simulations at these redshifts \citep[e.g.][]{samuel2026resolving}.

\subsection{Emission lines}
\label{sec:results:lines}

We detect no emission lines in the combined spectrum.
We searched for the rest-frame UV lines observed in some galaxies at $z>10$ (\Lya, \niv\,$\lambda1486$, \civ\,$\lambda1550$, \heii\,$\lambda1640$, \oiiiuv\,$\lambda1666$, and \ciii\,$\lambda1908$) by fitting, at the wavelength of each line for $z=\zspec$, an unresolved Gaussian at the PRISM resolution on a linear local continuum.
We do not detect any line with SNR\,$>3$. 
We do identify a tentative broad ($\approx 6$\,pixel-wide) excess near the location of \ciii\,$\lambda\lambda$1907,1909, but the feature is only $\approx 2.7\sigma$, and the broad shape appears more consistent with noise than an unresolved emission line.
The $2\sigma$ upper limits on the line fluxes are between $(5$--$10)\times10^{-19}$\,erg\,s$^{-1}$\,cm$^{-2}$, corresponding to rest-frame equivalent widths of 18--34\,\AA.
In particular, we derive an upper limit on the rest-frame EW of \niv\ of $<25$\,\AA.
We emphasize that these limits are not particularly constraining: the spectrum is too shallow to exclude \niv\ EWs at the level of GN-z11 or GHZ2.

\section{Discussion}
\label{sec:discussion}

\begin{figure*}
\centering
\includegraphics[width=6.5in]{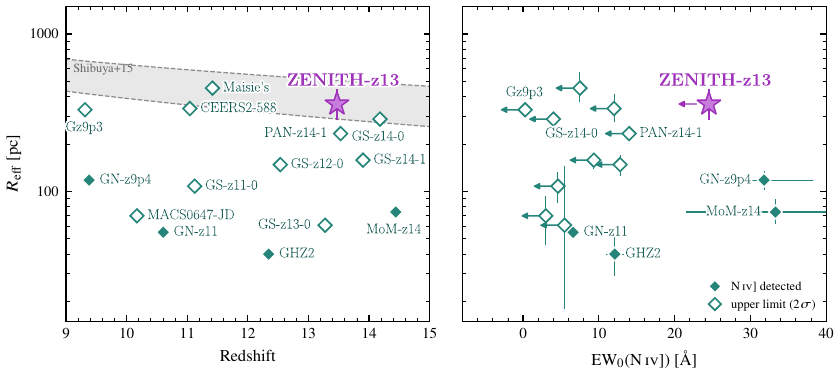}
\caption{Circularized effective radius versus redshift (\textit{left}) and versus the rest-frame equivalent width of \niv\,$\lambda1486$ (\textit{right}) for spectroscopically confirmed galaxies at $z>9$.
\target\ is the purple star; its $R_{\rm eff}$ is the circularized radius from the joint S\'ersic fit of Section~\ref{sec:results:uv}.
Filled diamonds mark galaxies with detected \niv\ emission, open diamonds $2\sigma$ upper limits.
Sizes are from \citet{ono2025morphological}, \citet{ono2023morphologies}, \citet{naidu2026cosmic}, \citet{donnan2026spectroscopic}, \citet{schaerer2024discovery}, \citet{boyett2024massive}, and \citet{hsiao2024jwst}; \niv\ measurements from \citet{bunker2023jades}, \citet{castellano2024jwst}, \citet{naidu2026cosmic}, \citet{schaerer2024discovery}, \citet{carniani2024spectroscopic}, \citet{donnan2026spectroscopic}, \citet{deugenio2024jades}, and \citet{harikane2025jwst}.
The limits for GS-z11-0, GS-z13-0, MACS0647-JD, and Gz9p3 are our own measurements on the archival NIRSpec spectra, made as in Section~\ref{sec:results:lines}.
The shaded band in the left panel is the size evolution of \citet{shibuya2015morphologies} for $0.3$--$10\,L^*$ galaxies, extrapolated from $z \leq 8$.}
\label{fig:size_niv}
\end{figure*}

\begin{table}[t!]
\centering
\caption{Properties of \target.}
\label{tab:properties}
\begin{tabular*}{\columnwidth}{@{\extracolsep{\fill}}lcc}
\hline\hline
Quantity & Units & Value \\
\hline
R.A. & (J2000) & 10:00:56.04 \\
Decl. & (J2000) & +02:13:19.6 \\
$z_{\rm spec}$ & -- & $\zspecfull$ \\
$\MUV$ & AB mag & $\muvfull$ \\
$\beta$ & -- & $\betafull$ \\
\multirow{2}{*}{$R_{\rm eff}$ (circ.)} & arcsec &  $0.105^{+0.026}_{-0.022}$ \\
~ & pc & $359^{+90}_{-77}$ \\
\hline
\multicolumn{3}{c}{Photometry} \\
\hline
F814W & nJy & $8.4 \pm 16.0$ \\
F115W & nJy & $0.9 \pm 11.4$ \\
F150W & nJy & $-0.4 \pm 14.8$ \\
F200W & nJy & $33.9 \pm 7.1$ \\
F277W & nJy & $51.3 \pm 8.2$ \\
F356W & nJy & $39.0 \pm 6.2$ \\
F444W & nJy & $35.8 \pm 10.5$ \\
\hline
\end{tabular*}
\end{table}

\target\ adds to the growing sample of luminous, spatially extended galaxies at $z>13$ (Figure~\ref{fig:size_niv}).
With a circularized effective radius of $R_{\rm eff}\approx360$\,pc, it joins GS-z14-0 and PAN-z14-1 among the extended systems that account for most of the brightest spectroscopically confirmed galaxies at these redshifts \citep{carniani2024spectroscopic,donnan2026spectroscopic}.
By contrast, GN-z11, GHZ2, and MoM-z14 reach similar UV luminosities but are several times smaller ($R_{\rm eff}\approx40$--75\,pc; \citealt{ono2025morphological,naidu2026cosmic}).
At similar luminosities, the compact galaxies therefore have mean UV luminosity surface densities $\approx10$--100 times higher than the extended ones.
\target\ is consistent with a picture in which high UV luminosities at these epochs frequently occur in extended sources. 
The resolved morphology of \target\ also suggests that the rest-frame UV light is dominated by stars, rather than an AGN.

The most compact luminous galaxies at $z>10$ all show strong \niv\ emission \citep{bunker2023jades,castellano2024jwst,naidu2026cosmic}.
GN-z11 and GHZ2 have both been interpreted as hosting accreting black holes \citep{maiolino2024small,chavezortiz2025significant}, and the nitrogen enhancement of GN-z11 has alternatively been attributed to a dense, cluster-dominated mode of star formation \citep{cameron2023nitrogen,charbonnel2023n,renzini2025on}.
\target's morphology doesn't demand either explanation, but whether extended galaxies in general lack strong nitrogen emission is less clear.
Although we detect no UV lines in \target, our $2\sigma$ limit of $\mathrm{EW}_0(\niv)<25$\,\AA\ does not exclude emission as strong as that in GN-z11 or GHZ2 \citep{bunker2023jades,castellano2024jwst}.
In fact, many of the existing spectra of extended $z>10$ galaxies cannot exclude GN-z11-like nitrogen emission (EW$\approx 7\,$\AA), with GS-z14-0 a notable exception (Figure~\ref{fig:size_niv}) due to its exceptionally deep data. 
Deeper spectroscopy is needed to establish whether the nitrogen emission of extended galaxies differs systematically from that of compact ones.

\target\ provides both a cautionary tale and grounds for optimism in measurements of the bright end of the UV luminosity function (UVLF).
The offset from $z_{\rm phot}\approx14.2$ to $z_{\rm spec}=\zspec$ highlights the tendency of photometric redshifts to overestimate the redshifts of genuine high-redshift galaxies \citep{hainline2024cosmos,donnan2026spectroscopic}.
This offset does not appear to be due to a damping wing or DLA, and including such absorption in the photometric redshift modeling \citep[e.g.][]{asada2025improving} only lowers the best-fit photometric redshift by $\approx0.5$.
Instead, because the break falls at the blue edge of F200W, modest photometric fluctuations (F200W $\approx0.5\sigma$ below and F277W $\approx1\sigma$ above the best-fit model) are enough to shift the redshift posterior.
Because galaxy number counts fall steeply with redshift, such fluctuations scatter galaxies upward in redshift more often than downward, biasing the photometric redshifts of the most distant candidates high \citep[a redshift analogue of Eddington bias;][]{serjeant2023objects}.
PAN-z14-1 shows a similar offset ($z_{\rm phot}\approx 14.5$, $z_{\rm spec}=13.53$; \citealt{donnan2026spectroscopic}).

At the same time, the confirmation of \target\ shows that even tentative photometric candidates can be real $z>12$ galaxies: its photometry alone does not rule out a low-redshift solution, with $\Delta\chi^2\approx1.2$ falling below the thresholds commonly used in selection \citep[e.g.][]{harikane2023comprehensive,finkelstein2024complete,hainline2024cosmos}.
The community's emphasis on the most robust photometric candidates at $z>12$ limits contamination, but such criteria can also exclude genuine members of the population.
To quantify this, we use the end-to-end completeness simulations of H.~B.~Akins et al.~(\textit{in prep}), injecting mock galaxies and testing recovery through the photometric pipeline and photometric redshift selection. 
The selection requires a best-fit photometric redshift $>8$, $P(z>8)>70\%$, $>5\sigma$ detections in at least two bands, and non-detections blueward of the Lyman break, but imposes no $\Delta\chi^2$ threshold (making it already more inclusive than many samples in the recent literature).
At the redshift, luminosity, color, and (most importantly) \textit{size} of \target, the completeness is only $\sim$\,$35$--$40\%$; this drops to $\sim 15\%$ when imposing a $\Delta\chi^2>4$ criterion \citep[e.g.][]{finkelstein2024complete,hainline2024cosmos}.
More such galaxies are likely missing from current photometric samples, and redder sources would suffer a similar incompleteness \citep[e.g.][]{donnan2025very,mitsuhashi2026discovery,rodighiero2026egs}.

The population of spectroscopically confirmed objects may therefore not reflect the true distribution of sizes among luminous galaxies at $z>13$. 
Extended sources are harder to confirm spectroscopically due to MSA slit losses and dilution of the signal over more of the detector.
In particular, compared to \target, an equally bright point source would only need one-third of the exposure time to be detected at the same SNR.
Spectroscopically confirmed samples may therefore favor compact galaxies, particularly in shallow observations, amplifying the photometric selection bias. 
That several of the brightest confirmed sources at $z>13$ are nonetheless extended is notable; measuring the intrinsic size distribution at these redshifts will require forward-modeling of both photometric and spectroscopic selection to account for biases.
These selection effects all impact measurements of the bright end of the UVLF: completeness corrections depend on the intrinsic size distribution of the population \citep[e.g.][]{ono2025morphological}, and systematic overestimation of photometric redshifts biases the UVLF high \citep[e.g.][]{mcleod2026search,weibel2026exploring}. 
The confirmation of \target\ is nonetheless encouraging.
A modest investment in spectroscopic follow-up of a representative subsample of less secure candidates would help measure the purity that stricter cuts are designed to protect and more fully characterize the diversity of galaxies at these early epochs.

\section{Summary}
\label{sec:summary}

We have presented \JWST/NIRSpec PRISM observations of \target, a galaxy in the COSMOS-Web field selected as a tentative $z>12$ candidate. Our main findings are as follows.
\begin{enumerate}[topsep=2pt, itemsep=-1pt, leftmargin=1.5em]
\item The PRISM spectrum shows a Lyman break at $\approx1.75\,\mu$m, giving a spectroscopic redshift of $z=\zspecfull$.
\item A Balmer break at $z\approx3.6$ is strongly disfavored based on the spectral slope and break amplitude.
\item With $\MUV=\muvfull$, \target\ is among the most luminous galaxies confirmed at $z>13$, and the fifth most distant spectroscopic confirmation.
\item \target\ is spatially resolved, with $R_{\rm eff}\approx360$\,pc, and is the third luminous, extended galaxy confirmed at $z>13$, after GS-z14-0 and PAN-z14-1.
\item We detect no rest-frame UV emission lines; the limit $\mathrm{EW}_0(\niv)<25$\,\AA\ ($2\sigma$) does not exclude nitrogen emission as strong as that in GN-z11 or GHZ2.
\item The photometric redshift overestimated the true redshift by $\Delta z\approx 0.7$, and the photometry alone could not exclude a low-redshift solution.
\end{enumerate}
Deeper PRISM or G235M spectroscopy would measure the profile of the Lyman break, constraining a proximate absorber, an IGM damping wing, or an ionized bubble, and would reach the \niv\ depths needed to compare \target\ with the compact, nitrogen-emitting galaxies.
At $z=\zspec$, H$\alpha$ falls at $9.50\,\mu$m, within reach of MIRI, and the H$\alpha$-to-UV ratio would test whether its high UV luminosity reflects a recent burst.

\begin{acknowledgments}
This work is based on observations made with the NASA/ESA/CSA \JWST.
The data were obtained from the Mikulski Archive for Space Telescopes at the Space Telescope Science Institute, which is operated by the Association of Universities for Research in Astronomy, Inc., under NASA contract NAS 5-03127 for \JWST.
These observations are associated with programs GO-7417 (ZENITH), GO-1727 (COSMOS-Web), and GO-5893 (COSMOS-3D).
HBA thanks NASA and acknowledges support through the Hubble Fellowship Program, awarded by the Space Telescope Science Institute, which is operated by the Association of Universities for Research in Astronomy, Inc., for NASA, under contract NAS5-26555.
\end{acknowledgments}

\facilities{\JWST (NIRSpec, NIRCam)}

\bibliographystyle{aasjournalv7}
\bibliography{references}

\appendix
\section{Spectra from individual visits}
\label{app:visits}

\begin{figure*}
\centering
\includegraphics[width=\textwidth]{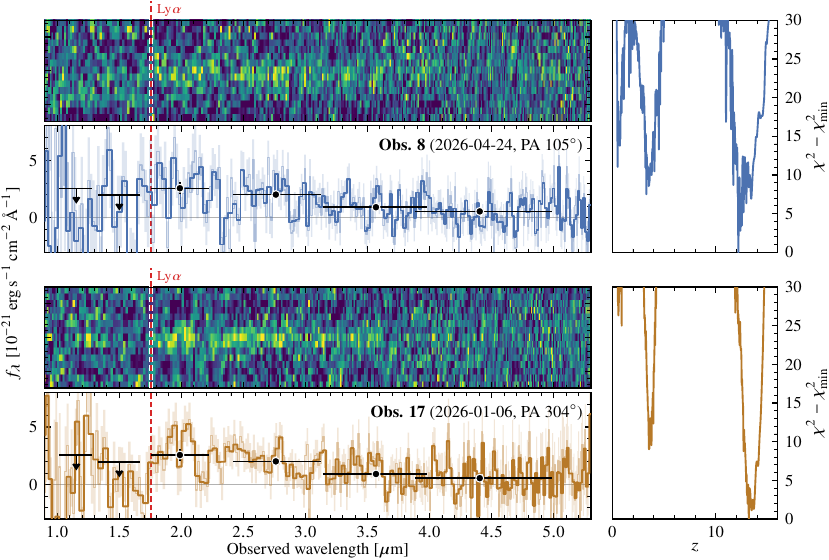}
\caption{The two NIRSpec/PRISM visits of \target, obs.~8 (top) and obs.~17 (bottom).
For each, we show the 2D SNR spectrum and the calibrated 1D spectrum, with the NIRCam photometry as in Figure~\ref{fig:overview}; the dashed line marks \Lya\ at $z=\zspec$.
The right-hand panels show $\chi^2(z)$ for the template fit to each visit.}
\label{fig:visits}
\end{figure*}

Figure~\ref{fig:visits} shows the two ZENITH observations of \target\ separately.
They were taken 2026 January 6 (obs.~17) and April 24 (obs.~8) at position angles $161^\circ$ apart, with the source at different positions within its shutter, so their noise, slit losses, and background shutters are independent.
Averaged over 1.8--2.6\,$\mu$m, the flux is $33.6\pm4.5$\,nJy in observation~8 and $44.0\pm3.5$\,nJy in observation~17.
Over 1.5--1.7\,$\mu$m, immediately blueward of the break, it is $-1.8\pm7.9$ and $-2.0\pm5.4$\,nJy.
The break is therefore detected in each visit alone, at $3.9\sigma$ in observation~8 and $7.1\sigma$ in observation~17.
It is weaker in observation~8 mainly because of that visit's lower SNR, due to the worse centering. 

Blueward of the break, each visit contains individual peaks that deviate from zero by up to $\approx3\sigma$, but these features do not repeat between the two visits.
The most significant positive peak in observation~8 lies at $1.047\,\mu$m ($+3.0\sigma$), where observation~17 is $-2.2\sigma$; the most significant in observation~17 lies at $1.262\,\mu$m ($+3.3\sigma$), where observation~8 is $+0.9\sigma$.
The same holds immediately blueward of the break: observation~8 has two positive pixels at $1.67$ and $1.69\,\mu$m ($+1.7\sigma$ and $+1.4\sigma$), while observation~17 is negative at the same wavelengths ($-1.3\sigma$ and $-2.3\sigma$).
Real emission blueward of the break, from a lower-redshift interloper, would appear at the same wavelength in both visits.

We have tested the accuracy of the pipeline uncertainties on the 1D extraction. 
Across all 415 PRISM spectra in the two ZENITH pointings, the pixel-to-pixel scatter matches the reported errors to within $\approx5\%$, including for both visits of \target.
Seven other sources were observed in both pointings; the scatter of the difference between the two visits is likewise consistent with the combined errors.
We therefore attribute the features blueward of the break to noise in the individual visits.
In the stacked spectrum they average down, and the flux blueward of the break is consistent with zero (Section~\ref{sec:results:redshift}).

Noise also explains why the two visits give somewhat different redshifts when fitted alone.
In NNLS template fits of each visit alone (Section~\ref{sec:results:redshift}), both disfavor $z<7$, by $\Delta\chi^2 = 7.5$ (observation~8) and $9.0$ (observation~17).
Observation~17 alone gives $z=13.20$, while observation~8 alone prefers $z=12.19$.
That preference comes from the continuum shape of observation~8 at 3.5--5.3\,$\mu$m and from its two positive pixels at 1.67--1.69\,$\mu$m, which a lower redshift places redward of \Lya.
The combined spectrum gives $z = 13.44$ from the same procedure, consistent with the adopted redshift.

\end{document}